\documentclass[prb,
twocolumn, 
superscriptaddress,showpacs,amsmath,amssymb]{revtex4}
\usepackage{amsfonts}
\usepackage{bm}
\usepackage{verbatim}
\usepackage{xcolor}

\usepackage{graphicx}

\begin{document}

\title{Second law of horizon thermodynamics}

\author{G.E.~Volovik} 
\affiliation{Landau Institute for Theoretical Physics, acad. Semyonov av., 1a, 142432,
Chernogolovka, Russia}

\date{\today}

\begin{abstract}
In the Page approach\cite{Page2005,Page2013,Page1976a,Page1976b} a black hole starts in a pure quantum state and evaporates by the Hawking radiation in a unitary process. In our approach, the black hole is a mixed state. The quantum tunneling process of Hawking radiation represents the quantum fluctuation, which is similar to the thermal fluctuation. This quantum fluctuation transforms the black hole into the less mixed state with the smaller entropy. However, the second law of thermodynamics is not violated. The further thermodynamic process either restores the initial entropy of the black hole or produces the state with the total entropy exceeding the initial entropy.  This is illustrated on example of the energy exchange between two black holes and on example of the energy exchange between the black hole horizon and the cosmological horizons in the Schwarzschild-de Sitter black hole.
\end{abstract}
\pacs{
}

\maketitle

 \tableofcontents
 
\section{Introduction}

We consider the entropy change after Hawking radiation from the black hole by quantum 
tunnelling. We start with the simplified model, in which there are no massless particles, i.e. all particles such as photons, fermions and gravitons are massive (of course, there is the problem with gravitons). Since there are no massless particles, the Page scenario,\cite{Page2005,Page2013,Page1976a,Page1976b} in which black holes of solar masses and above radiate almost entirely photons and gravitons, is not applicable. If the particle mass essentially exceeds the Hawking temperature, $m \gg T_{\rm H}$,  the entropy of the radiated particles considered by Page can be neglected as compared with the entropy of the horizon.
Then in the process of the Hawking radiation by quantum tunnelling, the black hole loses the mass $m$ of the radiated particle and its entropy decreases from $S(M)=4\pi M^2$ to  $S(M-m)=4\pi (M-m)^2 < S(M)$ (we use units $\hbar=c=G=1$).

The decrease of entropy after the quantum jump is the typical phenomenon. The quantum tunnelling process of Hawking radiation \cite{Paddy1999,Volovik1999,Parikh2000} is the rare event of quantum fluctuations. The rate of this process, $w \sim e^{-\frac{m}{T_{\rm H}}}$, can be expressed in terms of the change of the entropy after the Hawking radiation,\cite{Parikh2000} 
\begin{equation}
w \sim e^{-\frac{m}{T_{\rm H}}}=e^{\frac{\Delta M}{T_{\rm H}}}= e^{\Delta S}  \,,
\label{EntropyChange}
\end{equation}
and we consider $m\ll M$.
 This demonstrates that the entropy decreases after each quantum jump, 
$\Delta S<0$. This is similar to the thermodynamic fluctuations, which also lead to the decrease of entropy according to Landau and Lifshitz book.\cite{LL1980} Thermal and quantum fluctuations of the horizon area are also similar.\cite{Volovik2026JETP} These classical and quantum fluctuations both pertain to infrared physics, which means that quantum fluctuations do not create a cosmological constant problem.

Here we do not consider the Page entanglement of a black hole with the Hawking radiation. In our approach, the black hole is a mixed state, while the quantum jump transfers the black hole to a less mixed state with smaller entropy.\cite{Volovik2025} The subsequent discrete quantum jumps further decrease the entropy of the black hole step by step. This may suggest that the Hawking radiation of massive particles violates the second law of the black hole thermodynamics. Of course, the second law, which states that the total entropy does not decrease, is valid for the closed systems. That is why we first consider the situations where the system behaves as a closed one. We show that in these situations the second law is not violated by the Hawking radiation quantum jumps, and the entropy decrease after the discrete jumps is compensated by the continuous thermodynamic processes between the jumps.

One example of such situation is discussed in Section \ref{TwoHoles}, where we have two black holes with different masses $M_1$ and $M_2$ and thus with different entropies and temperatures of their horizons. Another example is the Hawking radiation in the Schwarzschild-de Sitter black hole
in Section \ref{SdSBH}, where also there are two horizons (black hole horizon and cosmological horizons) with different horizon entropies and temperatures. In both examples the first law is not violated by the quantum jumps. The total entropy of two horizons either is continuously restored after the quantum jump or continuously reaches the value, which is larger than the entropy before the jump. Also the heat flows  from the hotter horizon to the colder one.

In Section \ref{MinkowskiLimit} we consider the Schwarzschild-de Sitter black hole in the Minkowski limit. This limit corresponds to the infinite cosmological horizon, which implies that the second law remains valid even for the radiated massless matter. 

In Section \ref{Gravstar} the second law is applied to the black hole with the de Sitter core (gravastar\cite{Mottola2023,Visser2023,Mazur2004,Dymnikova1992}), to the contracting de Sitter and to the white holes.

\section{Hawking radiation and second law of thermodynamics}

\subsection{Flow of matter from hot black hole to the cold black hole}
\label{TwoHoles}

As an example of a closed system, let us consider a model system consisting of two black holes with masses $M_1$ and $M_2$, which exchange heat through the emission and absorption of particles with masses $m\ll M_1,M_2$. It is assumed that these black holes are far away from each other, so that the interaction between them can be ignored. We also assume that escape of the radiated particles to infinity is forbidden for some reason, which makes the system effectively closed system. 

For $M_2 > M_1$ and thus for $T_2 < T_1$, we may neglect radiation from the colder black hole, which is exponentially suppressed compared with the radiation from the hotter one for $m\gg T_1,T_2$. 
A particle emitted by a hotter black hole (with mass $M_1 < M_2$) has two possible paths it can subsequently take: it can be absorbed either by the same black hole or by the other black hole with mass $M_2$. In the first case, the total entropy is continuously restored. In the second case the total entropy continuously increases and its final value $S_{\rm f}$ exceeds the initial entropy $S_{\rm i}$ of the system before the quantum jump:\begin{eqnarray}
S_{\rm f}= 4\pi[(M_1-m)^2 + (M_2+m)^2]  >S_{\rm i}= 4\pi [M_1^2 +M_2^2 ],
\label{EntropyIncrease}
\\
{\rm for}\, M_2 > M_1 \,.
\nonumber
\end{eqnarray}

In the further processes of quantum jumps and subsequent evolutions, the entropy increases step by step, which means that the second law iof thermodynamics s not violated by the Hawking radiation jumps. Also the heat flows spontaneously from the hotter black hole with temperature $T_1$ to the colder black hole with temperature $T_2 <T_1$.  Although this does not lead to the equilibration of temperatures. The hot black hole becomes hotter and finally shrinks. The cold black hole becomes colder until this black hole reaches the equilibrium state with maximum entropy, which is restored after each quantum jump. 

The toy model of the closed system is also represented by the ensemble of black holes without matter.\cite{Volovik2025atom,Volovik2025atomA} From this  toy model it follows that the processes of splitting of black holes by macroscopic quantum tunnelling demonstrate the non-extensive Tsallis-Cirto $\delta=2$ statistics of the black hole ensemble, where the entropy is proportional to the square of the logarithm of probability:\cite{Tsallis2013,Tsallis2020}
\begin{equation}
S_{\delta=2}=\sum_i p_i \left( \ln \frac{1}{p_i}\right)^2 \,.
\label{nonextensive}
\end{equation}
And vice versa, from Eq.(\ref{nonextensive}) one can obtain the Bekenstein-Hawking entropy of a black hole, $S(M)=4\pi M^2$.\cite{Volovik2026JETP}  The reason is that the Eq.(\ref{nonextensive}) shows that it is the square root of the entropy which is extensive. This provides the well known non-extensive composition rule,
$\sqrt{S(M=M_1+M_2)}=\sqrt{S(M_1)}+\sqrt{S(M_2)}$, from which one may extract the Bekenstein-Hawking entropy $S(M)$.

Non-extensivity (or non-additivity) of the black hole entropy is a consequence of quantum correlations between the black holes in the processes of splitting. In the absence of these processes, the entropy of the ensemble of the black holes is extensive: it is the sum of their entropies, which is smaller than the correlated entropy, $S(M_1)+S(M_2)<S(M=M_1+M_2)$. 

The same takes place for the entropies of two horizons in the  Reissner-Nordstr\"om (RN) and Kerr black holes.\cite{VolovikKerr2026} The correlation between the inner and outer horizons gives rise to the  black hole entropy obeying the $\delta=2$ composition law, $S=(\sqrt{S_+} +\sqrt{|S_-|})^2$. For the RN black hole, the correlated entropy does not depend on the charge $Q$ of the black hole, $S(M,Q)=S(M,0)$, while for the Kerr black hole $S(M,J)=S(M,0)+ 4\pi J$. The correlated entropy is always larger than the sum of the entropies of two horizons,  $S>S_+ +S_- $.
Since the entropy of the inner horizon is negative, in the extremal limit the correlated entropy highly exceeds the additive entropy, $S\gg  S_+ +S_- $. 

Apparently, the Tsallis-Sirto entropy at $\delta=2$ is the only reliable example of non-extensive statistics that has real physical significance in our $3$-dimensional space.  For the black hole in the $d$-dimensional space, the Tsallis-Cirto parameter is $\delta= \frac{d-1}{d-2}$. The additivity of entropy is recovered in the limit of infinite space dimensionality, $d\rightarrow\infty$, where the role of the long-range interactions is reduced. Here the large dimensionality plays the similar role as the large number of particles $N\rightarrow \infty$ in the conventional thermodynamics.

\subsection{Heat exchange between horizons in Schwarzschild-de Sitter black hole}
\label{SdSBH}

Example of the heat exchange between the horizons is provided by the Schwarzschild-de Sitter (SdS) black hole, which has the black hole horizon and the cosmological horizon.\cite{BoussoHawking1996}  Thermodynamics of the SdS black hole is discussed in Refs. \cite{Volovik2023,Vergeles2026}. The black hole horizon is hotter than the cosmological horizon, $T_b>T_c$, and thus only the Hawking radiation by the black hole horizon is important. The radiated particle either returns back to the black hole, and the initial entropy is restored. Or the radiated particle escapes to infinity across the cosmological horizon. In the latter case the volume inside the cosmological horizon looses the energy $m$. As a result the area of the cosmological horizon increases thus increasing the total entropy of two horizons. For example, in the limit where the black hole mass $M \ll \frac{1}{4H}$ (with $H$ being the Hubble parameter), the loss of black hole entropy is
$\Delta S_b = -8\pi mM$, which is compensated by an increase in the entropy of the cosmological horizon:
\begin{equation}
 \Delta S=\Delta S_c+\Delta S_b=2\pi m/H  -8\pi mM >0\,.
\label{compensation}
\end{equation}
 This is in a full agreement with the second law of thermodynamics.

Also, the heat flows spontaneously from the hot black hole horizon to the cold cosmological horizon, until the state with maximum horizon entropy is reached: the black hole shrinks and one obtains the pure de Sitter state with fixed initial Hubble parameter $H$. This homogeneous de Sitter state has the local temperature,\cite{Volovik2025}  which is twice the Gibbons-Hawking temperature \cite{GibbonsHawking1977}, and correspondingly the local entropy density:
\begin{equation}
 T_{\rm dS}=\frac{H}{\pi}=2T_{\rm GH}\,\,,\,\, s_{\rm dS}=\frac{3}{4}H  \,.
\label{deSitter}
\end{equation}
The entropy $S_H$ of the Hubble volume $V_H=\frac{4\pi}{3H^3}$ coincides with the entropy attributed to the cosmological horizon:
\begin{equation}
 S_{\rm dS}(H) =s_{\rm dS}V_H=\frac{\pi}{H^2}=S_{\rm horizon} \,.
\label{deSitterEntropy}
\end{equation}
It is an example of the holographic bulk-horizon correspondence, see also Ref. \cite{Lobo2026a}.
 
It appears, however, that the pure de Sitter state is actually the quasi-equilibrium state, and its further evolution towards Minkowski vacuum is discussed in Section \ref{MinkowskiLimit}.

\subsection{Black hole in Minkowski background}
\label{MinkowskiLimit}

The pure de Sitter is thermodynamically unstable: the decrease of the Hubble parameter, $H \rightarrow 0$, leads the growth of the entropy of the cosmological horizon, $S_{\rm horizon}= \pi/H^2 \rightarrow \infty$, while the entropy density decreases, $s_{\rm dS} =(3/4)H \rightarrow 0$. The dynamical instability of the de Sitter state towards the creation of matter in theory with dynamical dark energy is discussed in Ref. \cite{Volovik2025}. The dynamical instability of de Sitter space in the infrared regime—albeit within the framework of a different approach—was discussed by Polyakov\cite{Polyakov2026} (see also Ref.\cite{Polyakov2018}). Anyway, ultimately, a Minkowski vacuum state is approached with its zero entropy density, $s_{\rm Minkowski}=(3/4)H=0$. 

On the other hand, the Minkowski vacuum state can be considered as the state with the entropy of the cosmological horizon approaching infinity, $S_{\rm Minkowski}= \pi/H^2 = \infty$. In this consideration, the Hawking radiation from the black hole immersed into Minkowski background does not violate the second law of thermodynamics.
The decrease in a black hole entropy -- occurring as a result of a quantum jump associated with Hawking radiation --  either is compensated, if the radiated particle is absorbed by the black hole, or is outweighed by growth of entropy of the Minkowski "cosmological horizon" at infinity, if the radiated particle escapes to infinity. 

As a result, the second law of horizon thermodynamics remains valid for the black holes in Minkowski background regardless of whether massless gravitons and photons are present in the system. As in the case of the radiation of massive particles, some of the created massless particles will be absorbed by the black hole, while others will escape toward the Minkowski "horizon at infinity". The total entropy increases and ultimately outweighs the negative jump caused by the Hawking radiation process. This demonstrates that the Minkowski state with its infinity is the source of irreversibility in the same manner as the horizon. The escape of some product of a quantum jump (for example, a photon) to infinity in Minkowski space may underlie what is known as the spontaneous collapse of the wave function.

\section{Gravastar, contracting de Sitter and white hole}
\label{Gravstar}

The second law  for the black hole thermodynamics has also the other important consequences. In particular, it is important for the thermodynamics of a gravastar --  the regular black hole with the de Sitter core.\cite{Mottola2023,Visser2023,Mazur2004,Dymnikova1992} The second law forbids the thermodynamic stability of such regular objects,\cite{Volovik2026} see also Refs. \cite{Ovalle2025,Kamenshchik2026,Kamenshchik2026b,Aoki2026,Lobo2026,Lobo2026a}.
The entropy increases in the process of transformation of a gravastar to the conventional Schwarzschild black hole with central singularity.\cite{Volovik2026} 

Another example is the contracting de Sitter,\cite{Volovik2025atomA}  such as the de Sitter core inside the gravastar. This de Sitter state  has negative Hubble parameter, $H<0$, and as a results its entropy density and the entropy associated with cosmological horizon are negative (compare with Eqs. (\ref{deSitter}) and (\ref{deSitterEntropy})
for expanding de Sitter):
\begin{equation}
 s(H)=\frac{3}{4}H=-\frac{3}{4}|H| \,\,,\,\, S(H)=s(H)V_H=-\frac{\pi}{H^2} \,,
\label{deSitterContracting}
\end{equation}
 For the contracting de Sitter, the second law leads to the Big Bounce scenario: the state with negative entropy $S(H)<0$ in Eq.(\ref{deSitterContracting}) collapses toward the Big Crunch with $H \rightarrow - \infty$ and thus with zero entropy, $S = -0$. Then the entropy changes sign to $S=+0$ and the Big Crunch transforms to the Big Bang with the growing positive entropy of the cosmological horizon, $S=\pi/H^2$. Entropy increases throughout the entire Big Bounce process. 

The similar growth of entropy from negative to positive may takes place for the conventional Schwarzschild black hole. The black hole can be transformed to the white hole with the same mass in the process of macroscopic quantum tunnelling.\cite{Rovelli2018} After this quantum fluctuation jump, the white hole may continuously transform back to the black hole. In this process, the entropy increases from a negative value $S_{\rm WH}=-4\pi M^2$, corresponding to a white hole, to a positive value $S_{\rm BH}=4\pi M^2$, corresponding to a restored black hole.\cite{Volovik2026} The negative entropy of a white hole is the manifestation of the extreme fine-tuning required to obtain such a state to emerge, see also Ref.\cite{Witten2025}. 

The macroscopic quantum tunnelling process, which describes the transformation of the black hole to the white hole, can be applied to the de Sitter vacuum. It describes the quantum tunneling from the expanding de Sitter with positive horizon entropy,  $S_{\rm horizon}= \pi/H^2$, to the contracting de Sitter with the same energy density, but with negative horizon entropy,  $S_{\rm horizon}= -\pi/H^2$. After this quantum jump, the horizon entropy is continuously restored across the Big Bounce.

\section{Conclusion}

Here we demonstrated that in spite of the decrease of the black hole entropy after the Hawking radiation quantum jumps, the second law of thermodynamics remains valid. The entropy continuously increases with time in the thermodynamic processes in the periods of time between the quantum jumps. A gradual increase in entropy, interrupted by quantum jumps downward, continues until a final thermodynamic equilibrium state with maximum entropy is reached. 

The considered approach is opposite to that considered by Page,\cite{Page2005,Page2013,Page1976a,Page1976b} in which the black hole starts in the pure quantum state. Instead, the black hole is considered as a mixed state, while the Hawking radiation quantum jump transfers this state into the less mixed state with lower entropy.  This approach is in agreement with the Weinberg proposal\cite{Weinberg2014} to treat the density matrix as the physical reality, rather than the state vector or wave function. This view is supported by the theory of pre-geometry.\cite{Diakonov2011,Diakonov2012,Wetterich2021,Wetterich2022,Wetterich2026,Akama1978} In this approach the space-time, with its tetrads, metric and distances, emerge from the pre-geometric quantum fields. This is accompanied by emergence of Dirac particles obeying quantum mechanics in terms of the Dirac equation. 
In the deep, pre-geometric, vacuum the distances between the points are absent, and thus the non-locality is the natural phenomenon, which is  inherited by the emerging quantum mechanics.  

The similarity between quantum and thermal fluctuations in the process of quantum tunneling associated with Hawking radiation and also the similarity between the quantum and thermodynamic fluctuations of the horizon area suggest that a form of (maybe non-extensive) thermodynamics of a complex macroscopic medium—referred to as the quantum vacuum—might lie at the foundation of a pre-geometric quantum field theory. If it is really so, then  "thermodynamics is the only physical
theory of universal content which ... will never be overthrown" as was predicted by Einstein. 
This also provides the support to the viewpoint that quantum field theory does not violate the second law of thermodynamics, which remains a fundamental law of physics, see the recent review paper.\cite{Ye2026} However, infinities remain the main challenge.

I thank Sergei N. Vergeles for discussions.

\end{document}